\documentclass[letterpaper]{article} 

\newif\ifproceedings
\proceedingsfalse \newcommand{\appref}[1]{\ifproceedings the full version\else\cref{#1}\fi}

\ifproceedings
\else
\usepackage[margin=1in]{geometry}
\usepackage[
  backend=biber,
  style=authoryear,
  natbib=true,        giveninits=true,    uniquename=false,
  maxcitenames=3,     maxbibnames=99,      isbn=false,url=false,doi=false,
  date=year, eprint=false
]{biblatex}
\DeclareDelimFormat{nameyeardelim}{\addcomma\space}  \DeclareNameAlias{sortname}{given-family}            
\let\cite\citep
\fi
\usepackage{graphicx} 
\usepackage{caption}   \usepackage{algorithm}
\usepackage{algorithmic}

\usepackage{newfloat}
\usepackage{listings}
\DeclareCaptionStyle{ruled}{labelfont=normalfont,labelsep=colon,strut=off} 
\floatstyle{ruled}
\newfloat{listing}{tb}{lst}{}
\floatname{listing}{Listing}

\usepackage{booktabs}

\ifproceedings\else
\usepackage{xcolor}
\usepackage{hyperref}
\hypersetup{colorlinks,allcolors=teal}
\fi

\usepackage{amsmath,amsfonts,amssymb,amsthm,mathtools,thmtools}
\usepackage{dsfont}
\usepackage{enumitem}
\setlist{noitemsep}
\setlist[description]{leftmargin=\parindent,labelindent=0pt}
\setlist[itemize]{leftmargin=\parindent,labelindent=0pt}
\usepackage[capitalize]{cleveref}
\newcommand{\IR}{\mathbb{R}}
\newcommand{\IN}{\mathbb{N}}
\newcommand{\bone}{\mathds{1}}
\newcommand{\dotcup}{\mathbin{\dot{\cup}}}
\newtheorem{theorem}{Theorem}
\newtheorem{proposition}{Proposition}

\newtheorem{definition}{Definition}

\newcommand{\punish}{\pi}
\newcommand{\nopunish}{\bar{\pi}}

\DeclareMathOperator*{\argmax}{argmax}

\title{Cooperation, Deterrence, and Institutions}

\author {
Paul Gölz,
    Joseph Y. Halpern\thanks{In fond memory of Joe, who passed away on February 13, 2026.}
}
\date{Cornell University}

\begin{document}

\maketitle

\begin{abstract}
Conditional cooperation refers to the empirical observation that players in real-world games often restrict themselves to socially approved strategies (rather than selfishly best-responding), but only if enough other players do the same.
We capture this effect through \emph{conditional cooperative equilibrium}, a solution concept applicable to arbitrary normal-form games in which a subset of each player's pure strategies is labeled as \emph{acceptable}.
In this equilibrium, each player may best respond, or they may best respond among only acceptable strategies provided that enough other players play acceptably.

Conditional cooperation might arise from a range of psychological and social processes.
We illustrate this by showing that conditional cooperative equilibrium may arise from a formulation as a psychological game, and by showing that conditional cooperative equilibria can be implemented through forms of punishment.
Finally, we examine the dynamics of cooperation.
\end{abstract}

\section{Introduction}
People do not always play games in the way that standard economic
theory suggests.
In particular, people are often willing to cooperate
in public-goods games or prisoner's dilemma if they think that other players are cooperating, even though non-cooperation would increase their payoff in the game.
This pattern of \emph{conditional cooperation} was prominently documented in an empirical study by \citet{FGF01fixed}, which finds
that in a one-shot public goods
game, roughly half the players act as conditional cooperators, that is, contribute more to a public good the more others contribute.\footnote{About one third of players never contribute (``free riders''), and the remaining players pursue other strategies.}
Conditional cooperation
has been frequently reproduced in later empirical studies \citep[see surveys by][]{Gachter07,Chaudhuri11}.
Now that AI agents increasingly interact with humans as peers, they require models for how their actions might promote or inhibit cooperative behavior among humans.

In this paper, we give a general
definition of conditional cooperation as an equilibrium notion, which is applicable to arbitrary games.
Roughly speaking, we assume that, for each player, a subset of pure strategies are designated as \emph{acceptable}.
If a player believes that sufficiently many other players
are playing an acceptable strategy, it is stable for them to restrict themselves to playing an acceptable
strategy; otherwise, their choices are unconstrained.

\looseness=-1
An obvious question in our setting is how the acceptable
strategies are determined and made common knowledge.
This is important since, as we show, any pure strategy profile can be an equilibrium
if we choose what are arguably ``unreasonable'' acceptable
strategies.
Rather than trying to characterize what counts as an
acceptable strategy (and limiting the solution concept to such
acceptable strategies), we assume that acceptability is
defined by external institutions.
This perspective echoes work by \citet{HW12}, in which an institution provides a classification scheme for ``wrongful'' actions in a legal order, and the notion by \citet{North90} of an institutional framework as ``the humanly devised constraints that shape human interaction.''
We have a broad view of
institutions.
They include social or group norms (``thou shalt not
kill'', you shouldn't let your cattle overgraze the field), laws (you must pay
your taxes), conventions (drive on the right), governments, churches,
and so on.

Cooperation appears in many real-world settings, to which we can apply our notion of conditional cooperative equilibrium.
Our solution concept reflects recurring features of these examples:
agreed-upon expectations on each individual's acceptable actions, individuals taking into account the level of rule adherence when deciding whether to adhere, and heterogeneity in individuals' adherence to the rule when faced with others' non-adherence.
Such motivating settings include:
\begin{itemize}
\item \citet{Ostrom90} documents examples of communities limiting their use of common-pool natural resources at a sustainable level.
A common feature is the emergence of institutions and ``Extensive norms \dots{} that narrowly define `proper' behavior'' for individuals.
Another commonality is monitoring processes, performed by the community members themselves and with (at least initially) low penalties for non-compliance, which suggests that much of their role is informing community members about compliance rates rather than deterrence.
Ostrom cites \citet{Levi89}: ``The compliance of each depends on the compliance of the others. No one prefers to be a `sucker.'{}''
\item Most individuals truthfully file their income tax returns,
and do so
  at rates much higher than predicted given low audit rates and low
  sanctions for under-reporting, even when accounting for risk
  aversion~\cite{AMS92}. 
Conditional cooperation seems to play a role in this pro-social behavior:
\citet{FT07} find that high perceptions of tax compliance predict higher motivation to pay taxes, and \citet{HLM+17} show that messages communicating that most residents pay their taxes on time effectively reduce late tax payments.
\citet{Traxler10}'s model for tax compliance incorporates a player-specific level of ``norm internalization'', which captures differing levels of openness to cooperation, similar to the individualized cooperation thresholds in our model.
\item Countries largely follow the laws of war (e.g., on the treatment of prisoners of war and civilians), illustrating that conditional cooperation can persist in adversarial relationships.
International treaties act as institutions by defining and publicizing which actions are acceptable, though enforcement is mainly left to reciprocal adherence by the warring parties~\cite{Morrow14}.
The effect of such treaties is not limited to signatories:
\citet{Bower15} lays out how the Antipersonnel Mine Ban Treaty lowered the use of these weapons, even by non-signatory great powers. The laws of war are an example where a wide range of (quite destructive) actions are left as acceptable to the players.
\end{itemize}

One more thread that we want to weave into our story is the role of punishment, which many papers show can increase cooperative, pro-social behavior~\cite{FG00,OWG92,BG13,HR89fixed}.
While our definition of cooperation does not mention punishment, we interrogate how the strategy profiles sustained by conditional cooperative equilibrium relate to those implementable by punishment (for fixed acceptable strategies).
For this, we define three notions of a \emph{deterrence game}, where punishment is either decided on by a separate player representing the institution, or by the players themselves in a decentralized manner.
We show that a simple centralized form of deterrence implements exactly the conditional cooperative equilibria if players' cooperation thresholds require all peers to cooperate, that decentralized punishment still enables spurious equilibria when players can correlate their in-game strategy and punishment decision, and that a more complex centralized punishment setup can implement our equilibria in full generality.

Our equilibrium does not commit to any specific mechanism for what moves players to conditionally cooperate.
Hence, it serves as a benchmark for behaviors compatible with conditional cooperation, against which we can compare the equilibria produced by player-internal (as in \cref{sec:psychological}) or social (as in \cref{sec:deterrence}) mechanisms.

\section{Conditional Cooperative Equilibrium}
\label{sec:equilibrium}
\subsection{Definition}
We now give our formal definition of conditional
cooperative equilibrium.
The idea is that if $i$ believes that sufficiently many
other players are playing an acceptable strategy, then $i$ is willing
to play an acceptable strategy as well.  To make this precise, we
consider games augmented with a set of acceptable strategy profiles
and cooperation thresholds.

Formally, an \emph{augmented game} is a tuple $G^+ = (N, S, u, A,\alpha)$,
where $N$ is a set of $n \geq 2$ players, $S = S_1 \times
\cdots \times S_n$ is a finite set of (pure) strategy profiles, and
$u = (u_1, \ldots, u_n)$ is the profile of utility functions of its \emph{underlying} normal-form game $G=(N, S, u)$.

In addition, an augmented game contains a profile of thresholds $\alpha = (\alpha_1, \ldots, \alpha_n) \in
([0,1] \cup \{\infty\})^n$, and a set of acceptable
strategy profiles $A = A_1 \times \cdots \times A_n \subseteq S$, which is the product of the sets
$A_i \neq \emptyset$ of pure strategies that society sees as acceptable for player $i$ to play.
For example, in a tax-paying setting, $A_i$ might consist of the single strategy of $i$ paying all their taxes or, in a less strict society, $A_i$ might consist of all tax-paying strategies in which $i$ does not fudge their taxes \emph{too much}.
The threshold $\alpha_i$ gives the lowest prevalence of cooperation among $i$'s peers that would make $i$ consider cooperation. 

A mixed strategy $\sigma_i$ is a probability distribution over $S_i$.
For a subset $T_i \subseteq S_i$, we write $\sigma_i(T_i)$ for the probability that $i$ plays a strategy in $T_i$.
A mixed-strategy profile $\sigma  = (\sigma_1, \ldots, \sigma_n)$ is a \emph{conditional cooperative equilibrium (CondCE)} in the augmented game $G^+$ if, for each player $i$, 
\begin{enumerate}[label=(\alph*)]
\item
$\sum_{j \neq i} \sigma_j(A_j) \geq
  \alpha_i \, (n-1)$
  and, for each pure strategy $\tau$ in the support of $\sigma_i$, 
  $\tau$ is a best response to $\sigma_{-i}$ among strategies in
$A_i$ (i.e., $\tau \in A_i$ and, for all strategies $\tau' \in A_i$, $u_i(\tau,\sigma_{-i})
  \ge u_i(\tau',\sigma_{-i})$), or
  \item each pure strategy $\tau$ in the support of $\sigma_i$ is a best response to $\sigma_{-i}$ among all strategies in
$S_i$.
\end{enumerate}

Thus, a player $i$ may be willing to play an acceptable strategy if the expected number of other players playing an acceptable strategy is at least an $\alpha_i$ fraction of $i$'s peers.
The $\alpha_i$ parameters allow us to model
different players' propensity towards cooperation. Those
with $\alpha_i = \infty$ will never cooperate when it is not in their
selfish interest, just as the ``free riders'' in the experiments of
\citet{FGF01fixed}.
Players $i$ with $\alpha_i = 0$ can be thought of as altruists, who may cooperate even if they are the only person to do so.
Most players, arguably, fall between these extremes. If cooperation levels are sufficiently high, they might also cooperate; but if cooperation lies below their threshold, they default to best-responding to avoid becoming a ``sucker''~\cite{Levi89}.

Note that branch (b) allows a player $i$ to play an
arbitrary best response (i.e., not necessarily one in $A_i$) even if
the average probability of the other players playing acceptably is at
least $\alpha_i$; that is, we are saying that selfishly best responding
and best responding subject to acceptability can both be stable. 
Our choice guarantees that every Nash equilibrium is a CondCE and hence CondCE always exists.
We discuss a variant of our definition, in which branch (b) of the definition is restricted to low levels of adherence, along with several other variants and extensions of CondCE, in \ifproceedings the full version.\footnote{\url{https://paulgoelz.de/papers/cooperation.pdf}}\else\cref{app:variants}.\fi

\subsection{The Role of Acceptable Strategies}
If no thresholds $\alpha_i$ are infinite, 
any pure strategy profile can be made a CondCE by defining this profile as the only acceptable profile.
Hence, studying which strategy profiles are CondCE for \emph{some} acceptable strategy set $A$ is not fruitful, but this question is meaningful in the context of a fixed $A$.

We could put constraints on the set of acceptable strategies;
for example, we could require it to consist of only Pareto efficient
strategy profiles, strategy profiles that maximize social welfare, or sets that are minimally restrictive subject to achieving some design goal~\cite{FT00}.
However, each of
these approaches excludes some strategy profiles that are worth
capturing in a notion of conditional cooperation, such as
adherence to inefficient or harmful norms~\cite{Thrasher18}. 
For example, in a tax
situation, suppose that player $i$'s action $t_i$ consists in paying a certain amount
of tax, bounded by the amount that player $i$ actually owes.
Let player $i$'s utility function be $\beta \cdot (t_1 + \cdots + t_n) - t_i$,
where $\beta > 1/n$.  If we 
define the acceptable strategies as players paying most of their taxes (for some reasonable notion of ``most''), many profiles of acceptable strategies are not Pareto efficient.

As suggested in the introduction, we deal with these problems by
assuming that the set of acceptable strategies is determined by some
institution external to the game that can also make the acceptable
strategies common knowledge (by announcing them, publishing guidelines
or rules, and so on).

\subsection{A Hybrid-Game Perspective}
\label{sec:hybrid}
On a formal level, one interesting aspect of our definition is that CondCE can be seen as equilibria in a hybrid game between the underlying normal-form game $G = (N, S, u)$ and its restriction to acceptable strategies $G|_A \coloneqq (N, A, u)$.
Indeed, note that each player $i$ in a CondCE is either best-responding among their full strategy set $S_i$ (branch (b)), or among their acceptable strategies $A_i$ (branch (a)), except that the latter must be supported by sufficiently high levels of peer cooperation.

We can hence express the set of all CondCE in the augmented game $G^+$ as
{
\[ 
\bigcup_{C \subseteq N} \left\{ \sigma \in \mathsf{NE}\big(N, (A_C, S_{-C}), u\big) \,\middle| \, \sum_{j \neq i} \sigma_j(A_j)  \geq  \alpha_i (n-1) ~ \forall i \in C \right\} \] }in terms of the Nash equilibria $\mathsf{NE}(\cdot)$ of normal-form games, in which a subset $C$ of players is bound by acceptability.
Conceptually, the players in $C$ find themselves constrained to the pure strategies in $G|_A$ whereas the players outside of $C$ are not constrained.

\looseness=-1
In this shape, one can directly read off that, for threshold vectors $\alpha, \alpha' \in ([0,1] \cup \{\infty\})^n$ where $\alpha \leq \alpha'$ element-wise, the CondCE for $\alpha$ will be a superset of those for $\alpha'$.
If all cooperation thresholds are $\infty$, the CondCE coincide with the Nash equilibria of the underlying game because the constraints in the set constructor are only satisfiable for $C = \emptyset$.

\looseness=-1
If all thresholds are $1$, the CondCE are exactly the union of the Nash equilibria of $G$ and $G|_A$.
In the next section, we will implement these equilibria with a simple form of centralized punishment, in which the punisher is only willing to uphold deterrence when it is costless, that is, if punishment is not carried out in equilibrium.
This also echoes the \emph{social laws} of \citet{ST97}, in which ``Each agent is presented with the opportunity to accept constraints on his actions, conditional on all other agents accepting similar constraints.''
Lower vectors of thresholds can enable additional CondCE, including ones where not all players play acceptably, but sufficiently many do.
This allows CondCE to model a practical robustness of cooperation:
for example, most people pay their taxes despite isolated cases of tax evasion.

\subsection{A Preference-Based Interpretation}
\label{sec:psychological}
We now implement CondCE in terms of an existing equilibrium notion and for transformed preferences, which yields one possible individual-level story for why players may behave according to CondCE.
Specifically, some players incur a psychological cost for violating the norm of playing acceptably~\cite{KW13}, but only if they believe that sufficiently many other players adhere to the norm.

By always allowing players to best respond (in branch (b) of the definition), CondCE expresses that it is uncertain from the game whether a player's actions will be bound by acceptability or not, which we reflect by each player having an unobserved type that is either \emph{selfish} or \emph{principled}.
Whereas selfish players' payoffs are entirely determined by the material payoffs of the normal-form game, principled players suffer a large psychological cost $c$,\footnote{Here and below, the large cost $c$ is a representation device for strong norm adherence. Lower costs would restrict branch (a) by requiring no temptation of an unacceptable strategy to exceed $c$.} caused by guilt or other negative emotions, if they act unacceptably and they simultaneously believe that peer cooperation was high enough to make the norm salient.
This model of norm internalization resembles, for example, that of \citet{Lopez-Perez08}, which also includes both types of players and higher costs for violating norms if they are more widely adhered to.

\begin{definition}
Given an augmented game $G^+$ and a type vector $\theta \in \{\mathsf{selfish}, \mathsf{principled}\}^n$, the \emph{norm-sensitive game} $G^\theta$ is a game with the same players and strategies.
Player $i$'s payoff, if the pure profile $s$ is played and they believe the other players are playing the mixed-strategy profile $\sigma_{-i}$ is
\begin{align*}
u_i^\theta(s; \sigma_{-i}) \coloneqq u_i(s) - c \cdot \bone\big\{&\theta_i = \mathsf{principled} \land s_i \notin A_i \land  \textstyle\sum_{j \neq i} \sigma_{j}(A_j) \geq \alpha_i \, (n-1)\big\},
\end{align*}
where $c > \max_{s \in S} u_i(s) - \min_{s \in S} u_i(s)$ for all players $i$.
Since $i$'s payoff depends on their beliefs on mixed strategies, this is a psychological game~\cite{GPS}.
An equilibrium $\sigma$ is a mixed-strategy profile such that no player $i$ can increase their expected payoff by changing their strategy, evaluated at correct beliefs $\sigma_{-i}$.
\end{definition}

In \appref{app:psychologicalproof}, we show that the CondCE of $G^+$ are equal to the union, across possible type vectors, of psychological Nash equilibria of the norm-sensitive games:
\begin{restatable}{proposition}{proppsychological}
\label{prop:psychological}
A mixed-strategy profile $\sigma$ is a CondCE iff there exists a type vector $\theta \in \{\mathsf{selfish}, \mathsf{principled}\}^n$ such that $\sigma$ is an equilibrium of the norm-sensitive game $G^\theta$.
\end{restatable}

\section{Conditional Cooperation and Deterrence}
\label{sec:deterrence}
Whereas the previous section implemented CondCE through a player-internal mechanism (guilt), we now investigate to what extent CondCE can be implemented through a social mechanism: namely, by different forms of
deterrence.
Our goal here is not to limit conditional cooperation to an implementation by threat of punishment. Instead, our goal is to relate the strategy profiles that are stable under conditional cooperation (for a fixed notion of acceptable strategies $A$) to the strategy profiles that can be implemented by strong, idealized forms of deterrence.

\subsection{Simple Centralized Punishment}
We begin by showing that a simple form of centralized punishment can implement exactly the CondCE in the case where all cooperation thresholds $\alpha_i$ are 1.
Formally,
we define a transformation that adds punishment to an arbitrary normal-form game $G = (N,S,u)$, yielding what we call a \emph{deterrence game}.
We denote the deterrence game based on $G$ and a set of acceptable strategy profiles $A = A_1 \times \cdots \times A_n \subseteq S$ by $G' = (N \dotcup \{0\}, S', u', A)$.
$G'$ is another normal-form game with one additional player $0$, who plays the role of the punishing institution.
Player $0$ has two pure strategies, either to punish all non-acceptable behavior ($s_0 =\punish$) or not ($s_0 = \nopunish$), while the strategies for the original players are as in $G$.
For each original player $i \in N$, the payoffs are given by the underlying game, except for a large cost $c > \max_{s \in S} u_i(s) - \min_{s \in A} u_i(s)$ if the institution enables punishment and $i$ plays unacceptably:
\[ u_i'(s_0, s_{-0}) \coloneqq u_i(s_{-0}) - c \cdot \bone\{s_0 = \punish \land s_i \notin A_i\}. \]
The institution pays a cost $f(k)$ for punishing, which varies in the number $k$ of players playing unacceptable strategies.
We assume that $f(0)=0$ (i.e., that punishment is costless if it is not enacted) and $f(k)>0$ for all $k>0$.
If the institution does not punish, it does not incur the cost:
\[ u_0'(s) \coloneqq - f(\textstyle\sum_{i \in N} \bone\{s_i \notin A_i\}) \cdot \bone\{s_0 = \punish\}. \]

Since the institution incurs a cost whenever the punishment is carried out and does not profit from punishment, it may only enable punishment if it believes that no unacceptable play will occur.
As we show in \appref{app:centralizedalphaoneproof}, in a Nash equilibrium of the deterrence game, the original $n$ players either play a Nash equilibrium of the game $G|_A$ with restricted strategy set $A$ (if there is a chance of punishment) or play a Nash equilibrium of the full game $G$ (if there is no chance of punishment).
As discussed above, this makes the projections of equilibria in the deterrence game coincide with the CondCE when all cooperation thresholds are $1$:

\begin{restatable}{theorem}{thmdeterrencecentralizedalphaone}
\label{thm:deterrencecentralizedalphaone}
Fix a normal-form game $G=(N,S,u)$ and acceptable strategy profiles $A$. Then, the following three statements are equivalent:
\begin{itemize}
\item $\sigma$ is a CondCE for the augmented game with all thresholds $1$.
\item There exists $\sigma_0 \in \Delta(\{\punish, \nopunish\})$ such that $(\sigma, \sigma_0)$ is a Nash equilibrium of the deterrence game $G'$.
\item $\sigma$ is a Nash equilibrium of $G$ or of the game $G|_A$ restricted to acceptable strategies.
\end{itemize}
\end{restatable}

\subsection{Decentralized Punishment}
In the previous section, punishment was decided upon by an entity separate from the players (say, a court).
In other settings, the players themselves decide whether unacceptable behavior should be punished.
If we distribute the role of the institution in the previous subsection across the players, we can almost recover the characterization of the previous model:
if players cannot correlate their punishment decision with their own mixed strategy, it goes through; if, however, such correlation is possible, this may fail to rule out additional, spurious Nash equilibria.

To reduce the notational burden on the reader, we only sketch this model here and defer the formal definition of these games and the proofs to \appref{app:decentralizedpunishment}.
In a nutshell, each player in a given normal-form game now chooses both a pure strategy in the underlying game and whether to participate in punishment or not.
A player's payoff is a sum of their underlying-game payoff; a large cost if they play unacceptably and at least one player chooses to punish; and a further cost if they choose to participate in punishment and at least one player is indeed punished.

In this decentralized variant, it still holds that any CondCE (for thresholds 1) can be implemented as a Nash equilibrium of the decentralized deterrence game (for appropriate punishing strategies).
Conversely, Nash equilibria of the decentralized deterrence game yield CondCE if we project away the punishment component of the strategies, except in one specific configuration.
In particular, the projection is always a CondCE if a player $i$'s mixed strategy must independently randomize over their strategy in $S_i$ and their decision whether to punish.
When this independence is not enforced, there is one case left with spurious, non-CondCE behavior:
when only one player $i$ ever punishes, and this player plays sometimes acceptably and sometimes not, but punishes only when they play acceptably.

\begin{restatable}{theorem}{thmdecentralizeddeterrence}
Fix a normal-form game $G$ and acceptable strategy profiles $A$. Denote the augmented game with thresholds 1 by $G^+$ and the decentralized deterrence game by $G''$.
\begin{itemize}
\item If $\sigma$ is a CondCE for $G^+$, it can be paired with individual punishment strategies into a Nash equilibrium of $G''$.
\item If, in a Nash equilibrium of $G''$, each player $i$ mixes their strategy in $G$ and their punishment decision independently, then the projection of this equilibrium on the strategies in $G$ forms a CondCE of $G^+$.
\item If, in a Nash equilibrium of $G''$, the number of players who punish with positive probability is zero or at least two, the projection of this equilibrium on the strategies in $G$ forms a CondCE of $G^+$.
\end{itemize}
\end{restatable}

To illustrate such a spurious equilibrium in deterrence, consider the following matrix game $G$:
\begin{center}
\begin{tabular}{rccc}
\toprule
& \underline{L} & \underline{C} & R \\
\midrule
\underline{T} & $(3,0)$ & $(1,1)$ & $(0,4)$ \\
B & $(3,3)$ & $(2,1)$ & $(1,4)$ \\
\bottomrule
\end{tabular}
\end{center}
Let the underlined pure strategies be acceptable, thresholds be $\alpha_1 = \alpha_2 = 1$, and the cost of being punished be 10.
Consider an equilibrium in which player 2 plays deterministically $(L, \nopunish)$, and player 1 mixes half-half between $(T, \punish)$ and $(B, \nopunish)$.
In this profile, player 2 obtains an expected payoff of 1.5, and is deterred from switching to $R$ because the 50\% probability of getting punished outweighs the benefits.
Player 1 obtains a payoff of $3$; punishment never occurs when they play their unacceptable strategy $B$, and when they enable punishment, everyone plays acceptably and punishment is cost-free.
This guarantees player 1 a payoff that is greater than in the equilibria corresponding to CondCE, which are the unique Nash equilibrium $(B, R)$ of $G$ and the unique Nash equilibrium $(T, C)$ of $G|_A$.

To previous discussions of punishers who misbehave themselves \citep[e.g.,][]{HM17}, we add a failure mode that applies even when punishment applies to all defectors, wherein the punisher avoids hurting themselves by correlating punishment and defection.
By contrast, two or more players punishing with positive probability will keep each other honest in our model.

\subsection{Complex Centralized Punishment}
When they worked, the deterrence mechanisms so far were only able to implement the CondCE when all thresholds are $1$.
That is, besides the unrestricted Nash equilibria of $G$, they were only able to make stable strategy profiles in which every single player plays acceptably.
Since we are interested in the more robust behaviors enabled by CondCE with lower thresholds, we here propose a more complex, centralized punishment setup that can implement the CondCE for any given vector of thresholds.
The punishing institution knows about each player's threshold and can punish individual players.
Due to these assumptions, this section serves as an implementation result, not a model for practical institutions.
We again defer some of the formal treatment to \appref{app:complexcentralizedpunishment}.

Given $G$, $A$, and a vector of cooperation thresholds $\alpha_i$, we define a complex deterrence game $G'''$, again adding a player $0$ representing the institution.
This institution's strategies are now a subset of $[0,n] \times \{\punish, \nopunish\}^n$.
Conceptually, the institution estimates the number $0 \leq \lambda \leq n$ of acceptable strategies being realized and decides for each of the original players $i \in N$ whether to punish them ($\rho_i = \punish$) or not ($\rho_i = \nopunish$).
(The institution's double role in highlighting information about adherence as well as punishment echoes our discussion of \citet{Ostrom90} in the introduction.)
Its punishment decision for player $i$ happens under the constraint that they can only punish $i$ if $\lambda \geq \alpha_i \, (n-1) + 1$, that is, if the estimated level of compliance meets $i$'s required threshold (plus one, since a player facing punishment complies in equilibrium).
In equilibrium, a scoring component in the payoff forces $\lambda$ to equal the expected number of adhering players, and as a result the constraint implies that the institution can only punish $i$ when $i$'s cooperation threshold is genuinely met.
The strategies and payoffs for the original players $i$ are as in our first centralized deterrence game (now, $c > \max_{s \in S} u_i(s) - \min_{s \in S} u_i(s)$), except that they now depend on whether punishment is activated for $i$ specifically.
Finally, the institution has a payoff
\begin{align*}
u_0'''((\lambda, \rho), s_{-0}) \coloneqq &- \gamma \cdot (\lambda - \textstyle\sum_{i \in N} \bone\{s_i \in A_i\})^2 - f(\textstyle\sum_{i \in N} \bone\{s_i \notin A_i \land \rho_i = \punish\}),
\end{align*}
where $\gamma>0$ is an arbitrary scaling factor and $f$ is as before.
That is, the institution incurs a loss according to the mean squared error of its prediction $\lambda$ (a proper scoring function), in addition to the cost for any punishment actually enacted.

\begin{restatable}{theorem}{thmcomplexdeterrence}
\label{thm:complexdeterrence}
Fix an augmented game $G^+$ (with arbitrary thresholds). Then, $\sigma$ is a CondCE for $G^+$ iff there exists a mixed strategy $\sigma_0 \in \Delta([0,n] \times \{\punish, \nopunish\}^n)$ such that $(\sigma, \sigma_0)$ is a Nash equilibrium of the complex deterrence game $G'''$.
\end{restatable}

All three notions of deterrence we have discussed make idealized assumptions that make punishment more effective than it would likely be in the real world.
First, we assume that the punishment perfectly targets players that play unacceptable strategies.
Of course, in most real-world settings, an institution (or other players) can only imperfectly monitor the players.
Our model also does not incorporate that monitoring might be costly, even when all players adhere.

Finally, we assume that the institution decides on whether to enable punishment simultaneously with the players' choices and cannot go back on this decision after observing the players' actions.
This modeling choice enables punishment to successfully deter non-acceptable strategies in some equilibria.
If, instead, punishment were decided on after seeing the strategies in the underlying game $G$, then (in subgame-perfect Nash equilibrium) the threat of punishment would not be credible since it is costly to the punisher.
This difficulty of upholding costly punishment has been discussed at
length, for example by \citet{FM86}, \citet{HW12}, and \citet{Yamagishi86}.

\section{Dynamics of Cooperation}
\label{sec:dynamics}
Because CondCE is a rather permissive solution concept, we initiate the study of equilibrium selection.
Indeed, since the definition of CondCE allows a player whose cooperation threshold is met to either play acceptably or selfishly best respond, there can be a wide range of more and less cooperative equilibria.
We study two response dynamics that describe how players may arrive at an equilibrium.

\looseness=-1
For this, consider a game in which each of $n$ players has two strategies, to \emph{cooperate} or \emph{defect}.
We assume that defecting strictly dominates cooperating, and that cooperation is the only acceptable strategy for each player.
This underlying game may, for example, be the Prisoner's Dilemma, an investment game, or another form of the tragedy of the commons.

Recall from \cref{sec:psychological} that CondCE encapsulates uncertainty about which of two types of best response each player will follow: the principled type, which cooperates if their cooperation threshold is met and defects otherwise, and the selfish type, which always defects.
By choosing which type is active when, we will get two distinct dynamics.

\subsection{Compulsive Cooperation Dynamics}
\label{sec:compulsive}
For now, we assume that players' behavior always follows the principled type.
This leads to the following best-response dynamic over pure strategies: 
Each player $i$ calculates what fraction of their peers are currently
cooperating. If this fraction is at least $\alpha_i$, $i$ responds by
cooperating; otherwise, $i$ responds by defecting.

Observe that any equilibrium of these best-response dynamics is a
(pure) CondCE, given our assumption that only cooperation is
acceptable and that defection is a dominant strategy. 
We call these dynamics the \emph{compulsive cooperation dynamics} because they assume that, whenever a player's threshold for peer cooperation is met, the player cooperates, whereas our definition of CondCE would also allow the player to defect (branch (b)).
Despite the name, these dynamics allow for a subset of
always uncooperative players, by setting their threshold $\alpha_i$ to
infinity. 
But they cannot capture players who, over the course of the dynamics, sometimes cooperate at their threshold and sometimes defect, an option that we will return to further below.

The compulsive cooperation dynamics in the game we consider are exactly a \emph{threshold model} as defined by \citet{Granovetter78}.
\citeauthor{Granovetter78}'s work was originally motivated by describing rioting in crowds (where an individual may only be willing to participate if the number of rioters exceeds some threshold), but is applicable to many other settings of group-influenced behaviors.
Perhaps the most interesting feature of these models is the possibility of behavior cascades, where a single rioter's action might grow by pulling in more and more rioters or might remain contained, as a result of minor differences in the crowd's distribution of thresholds.
The same is true of our model, where the exact distribution of thresholds will determine the viable levels of cooperation.

We now investigate the equilibria of compulsive cooperation dynamics.
(This analysis is equivalent to that of \citet{Granovetter78}, but we present it in a terminology that we find slightly more natural.)
Without loss of generality, let players be ordered by increasing
cooperation threshold, so that $\alpha_1 \leq \alpha_2 \leq \cdots
\leq \alpha_n$. 
Intuitively, players with lower indices are more open to cooperation.

\begin{restatable}{proposition}{granovetterprop}
In any equilibrium of the compulsive cooperation dynamics, a prefix $\{1, \dots, t\}$ of the players
  cooperates, and the remainder of the players defect. 
Such a prefix for $t \in \{0, \dots, n\}$ is stable iff
\begin{enumerate}
\item[(i)] $t=0$ and $\alpha_1 > 0$;
\item[(ii)] $t=n$ and $\alpha_n \leq 1$; or
\item[(iii)] $1 \leq t \leq n-1$, $\alpha_t \leq \frac{t-1}{n-1}$, and $\alpha_{t+1} > \frac{t}{n-1}$.
\end{enumerate}
There always exists a (pure) equilibrium of the compulsive cooperation dynamics.
\end{restatable}
\begin{figure}[tb]
\centering
\includegraphics[width=.45\linewidth]{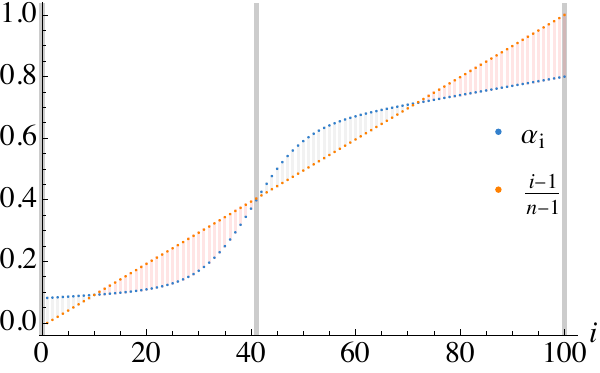}
\caption{Visualization of the distribution of $\alpha$ for an example
  instance with $n=100$ players. Grey vertical lines indicate the equilibria of compulsive
  cooperation dynamics: $t=0$, $t=n$, and the single point ($t=41$) where the $\alpha$ curve crosses the affine curve from below.} 
\label{fig:alpha}
\end{figure}
We defer the proof to \appref{app:granovetterproof}.
The equilibria can be graphically read off by considering two curves, each over an x-axis ranging over player indices $i = 1, \dots, n$.
The \emph{$\alpha$ curve} maps each $i$ to the $i$-th lowest threshold $\alpha_i$, while the \emph{affine curve} maps $i$ to $\frac{i-1}{n-1}$.
No cooperation ($t=0$) is an equilibrium iff the $\alpha$ curve starts out above the affine curve ($\alpha_1 > 0$); full cooperation ($t=n$) if the $\alpha$ curve ends up no higher than the affine curve ($\alpha_n \leq 1$); and any intermediate point $t$ represents an equilibrium if the $\alpha$ curve crosses the affine curve from below, specifically if $\alpha_t \leq \frac{t-1}{n-1}$ and $\alpha_{t+1} > \frac{t}{n-1}$.
In particular, it must hold for each interior equilibrium $t$
that $\alpha_{t+1} > \alpha_{t} + \frac{1}{n-1}$; that is, player $t+1$ has
a substantially higher cooperation threshold than player $t$. 
Note that points where the curves cross in the other direction do not correspond to equilibria.

\subsection{Random Cooperation Dynamics}
\label{sec:randomdynamics}
\looseness=-1
So far, we assumed that players whose cooperation threshold is
met always cooperate (like the principled type), although  CondCE also allows them to best respond (like the selfish type).
Here, we consider random dynamics in which these players selfishly best-respond with a fixed probability $0 < \epsilon < 1$.
So players are randomizing between the two types, but
giving larger probability to the principled type (i.e., conditional cooperation) if $\epsilon$ is small.
This can be seen as a mutation process in the style of \citet{KMR93} for principled players, except that mutations are one-sided towards selfish behavior to match the definition of CondCE. An even closer match is \citet{BR16}, whose players randomly choose between two response types (intuitive/deliberated, in our case principled/selfish).

These random cooperation dynamics are defined as a Markov chain whose state is the subset of players who cooperate.
At time step 0, each player cooperates independently with probability $1-\epsilon$, which corresponds to the optimistic scenario in which each player's cooperation threshold is met.
In each subsequent timestep, a player $i$ is selected uniformly at random.
This player compares the current level of cooperation among their peers with their threshold $\alpha_i$; if cooperation lies below this threshold, the player defects.
If the cooperation is at least $\alpha_i$, the player flips a biased coin and cooperates with probability $1-\epsilon$ and defects otherwise.

\begin{figure}[tb]
\centering
\includegraphics[width=.65\linewidth]{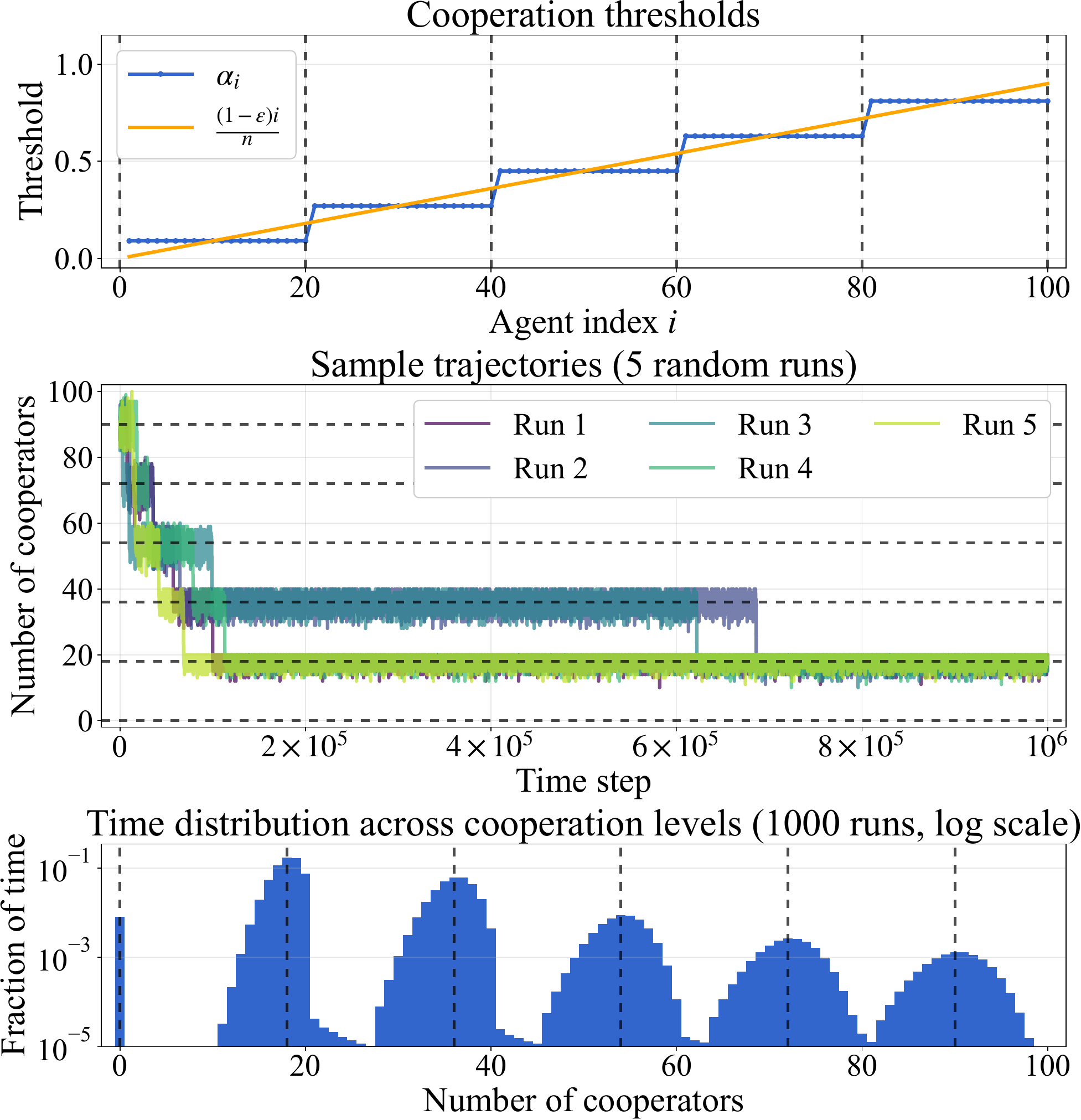}
\caption{Runs of the random cooperation dynamics for $n=100$ players and $\epsilon = 0.1$ for 1,000,000 time steps. Dashed lines in middle and bottom panel mark equilibrium cooperation levels predicted by the fluid approximation, at $(1-\epsilon)$ fraction of crossing points (dashed lines in top panel).}
\label{fig:randomdynamic}
\end{figure}
\Cref{fig:randomdynamic} illustrates several runs of these random cooperation dynamics on an instance with $n=100$ players and a distribution of $\alpha$ (shown in the figure's top panel), designed to have several strongly attracting equilibria according to the fluid approximation described below, which lead to several visible modes of cooperation levels over the course of the experiments (bottom panel, averaged over 1000 runs).
Each run consists of 1,000,000 time steps.
The experiment code is on \url{https://github.com/pgoelz/conditionalcooperation}.

As a fluid approximation, suppose that, instead of this random process, each player were replaced by a $1-\epsilon$ mass of players who compulsively cooperate as before and an $\epsilon$ mass of players who never cooperate (i.e., with cooperation threshold $\infty$).
This situation reduces to the compulsive cooperation setting, which would then predict equilibria of cooperation at a $(1-\epsilon)$ fraction of where the curve of $\alpha_i$ crosses the line $\frac{(1 - \epsilon) \, i}{n}$ from below.
Indeed, the middle panel of \cref{fig:randomdynamic} shows that the level of cooperation in five runs of the dynamic tends to idle around these predicted equilibrium levels (dashed horizontal lines).

However, the fluid analysis above does not predict another striking feature, namely that the level of cooperation tends to ultimately drop to the next-lower predicted equilibrium.
This can be explained with an asymmetry of random cooperation dynamics:
On the one hand, from any state of the Markov chain, there is always a positive probability of reaching any lower level of cooperation, because a player can turn into a selfish type and defect with probability $\epsilon$, no matter how high cooperation levels are.
On the other hand, however, it is not always possible to reach higher levels of cooperation again.
Indeed, if at any point, all cooperators are contained in a prefix $1, \dots, t$ of players such that $\alpha_{t+1} > t/(n-1)$, the cooperation thresholds of players $t+1, \dots, n$ will from that point on never be met again, so cooperation outside of this prefix is no longer possible, even if all players act like the principled type.
In particular, this shows that, in the limiting distribution of the Markov chain, cooperation will be limited to the smallest such prefix (proof in \appref{app:dynamicproofs}):
\begin{restatable}{theorem}{thmrandomlimit}
\label{thm:randomlimit}
Fix the smallest $0 \leq t \leq n-1$ such that $\alpha_{t+1} > t/(n-1)$, or set $t \coloneqq n$ if no such $t$ exists.
In the limiting distribution of the random cooperation dynamics, the number of cooperators is supported on exactly $\{0, \dots, t\}$.
\end{restatable}
If, say, $\alpha_1 > 0$ as in \cref{fig:randomdynamic}, there will be no cooperation at all in the steady state.
This observation mirrors the finding of
\citet{FG10}
(in a slightly different setting) that cooperation tends to decrease over time.
It also mirrors our intuition that cooperation can easily be lost, but requires efforts to increase.
Despite this negative take-away, \cref{fig:randomdynamic} also shows that cooperation can persist over very long durations without reaching the no-cooperation steady state.

\section{Related Work}
\label{sec:relatedwork}
There is a wide range of related work on conditional cooperation in
economics, political science, psychology, philosophy, and computer
science. We briefly discuss the highlights here.

Our formalization of conditional cooperation is distinct from related models we are aware of.
For example, norm-sensitive models like \citet{Lopez-Perez08} choose a specific payoff transformation, whereas we define a mechanism-agnostic benchmark.
Works on social laws \citep[e.g.,][]{Tenn96} and implementation by simple punishment mechanisms (as in \cref{thm:deterrencecentralizedalphaone}) also restrict pure strategies to subsets but do not capture partial compliance.
\citet{Ca} and \citet{HR1} derive constraints on profiles from the payoffs of the underlying game, whereas our notion of acceptability is exogenous and can capture, for example, inefficient norms.
Rationalizability with the material payoffs cannot support strictly dominated strategies whereas CondCE can (e.g., \cref{sec:compulsive}), and CondCE can capture altruistic behavior reducing a player's payoff below their minmax level, which cannot be captured by repeated play and the folk theorem.

We have given a few examples of conditional cooperation in the real
world in the introduction.  There is a great deal of related
work on norms and social laws.  For example, \citet{Gauthier06}  has a notion of ``constrained
maximizers'', who refrain  from fully maximizing their utility when
they expect their opponent 
to also be a constrained maximizer (and cooperation is beneficial),
but are selfish when faced with a ``straightforward maximizer''.

There has also been a great deal of work on social norms, the role
they play (especially in terms of coordination in games), and how they
arise; see the overview by \citet{BMS23}. \citet{Guala16} relates social norms and institutions, 
arguing that institutions can be viewed as sets  of rules in
equilibrium.
Conditional cooperation is related to the notion of
reciprocity; ``I'll cooperate if you cooperate''. 
\citet{BG13} have an extensive discussion of reciprocity, with
numerous pointers to related work.

\section{Conclusion}
We have introduced a notion of conditional cooperative equilibrium and
related it to punishment, as well as studying its dynamics.  Our
notion highlights the role of institutions in defining acceptable
strategies, and has deep connections to work on social norms,
reciprocity, and artificial social laws.
For future work, the most pressing questions are to better understand equilibrium selection and how the ideas of this paper can be used in designing interventions and mechanisms, a topic already considered informally in empirical work~\cite{FM04,GCG08,HLM+17,SNC+07}.

\section*{Acknowledgments}
We thank Gillian Hadfield and Sonja Kraiczy for pointers to the literature on conditional cooperation and threshold models, respectively.
We thank the anonymous reviewers for helpful suggestions.
This work was partially supported by the National Science Foundation under grant number CCF-2543553. \medskip

\noindent \textbf{Use of AI Tools.}
Whereas this paper is entirely written by the authors, we used AI tools throughout the research project.
We used dialogue with different chatbots (Claude, Gemini, and ChatGPT, several versions over time) to brainstorm possible directions, to point us to additional relevant literature, and to proofread the manuscript.
The code for the experiments in \cref{sec:randomdynamics} was written by Claude Code and manually proofread.

\printbibliography

\ifproceedings\else
\onecolumn
\appendix
\crefalias{section}{appendix}
\crefalias{subsection}{subappendix}      \crefalias{subsubsection}{subsubappendix} 

\section*{APPENDIX}

\section{Variants and Extensions}
\label{app:variants}
Instead of always allowing arbitrary best responses, we could have
restricted $i$ to use branch (b) of the definition of CondCE only if
the average probability of cooperation is less than $\alpha_i$, essentially assuming principled-type behavior from all players.
Assuming that $\alpha_i \leq 1$ for all $i$, even the more restricted notion of equilibrium always exists since any Nash equilibrium in the normal-form game $(N, A, u)$ is a CondCE.
If some $\alpha_i$ is infinite, such an equilibrium need not exist:

\begin{proposition}
For some augmented games, the variant of CondCE in which branch (b) is only possible when $\sum_{j \neq i} \sigma_j(A_j) < \alpha_i \, (n-1)$ is not satisfied by any strategy profile.
\end{proposition}
\begin{proof}
Consider an augmented game with two players, based on the following matrix game:
\begin{center}
\begin{tabular}{rcc}
\toprule
& \underline{L} & R \\
\midrule
\underline{T} & $(0,0)$ & $(0,1)$ \\
B & $(1,1)$ & $(1,0)$ \\
\bottomrule
\end{tabular}
\end{center}
Let the underlined pure strategies be acceptable, and let $\alpha_1 = 1$ and $\alpha_2 = \infty$.

This game has no CondCE following the stricter variant of the definition.
For the sake of contradiction, suppose that such an equilibrium $\sigma$ exists.
Proceed by a case distinction based on whether $\sigma_1(T)$ is greater than, less than, or equal to $\sigma_1(B)$.
Note that, since player~2 has an infinite threshold, they will always just best-respond among the full strategy set, according to the modified branch (b).

If $\sigma_1(T) > \sigma_1(B)$, player 2 best responds by playing $R$. But, since $R$ is unacceptable, player~1's cooperation threshold is not reached. So player~1 must be playing according to branch (b), where they best-respond to $R$ by deterministically playing $B$, which contradicts the assumption made in this case.

If instead $\sigma_1(T) < \sigma_1(B)$, player 2 best responds by playing $L$. Since player 2 deterministically cooperates, the restricted variant of CondCE only allows player~1 to play according to branch (a).
Since $T$ is the unique acceptable strategy for player 1, they must be playing $T$ deterministically, but that contradicts the case assumption.
(Our main definition of CondCE allows player~1 to use branch (b), and as a result $(B, L)$ is a pure-strategy CondCE according to that main definition.)

Finally, we consider the case where $\sigma_1(T) = \sigma_1(B) = 1/2$.
But, in this case, player 1 is neither best responding among mixtures of acceptable strategies (because they play the unacceptable strategy $B$ with positive probability), nor best-responding among all strategies (because they play $T$ with positive probability even though it is strictly dominated).
So neither branch (a) nor branch (b) applies, which contradicts the assumption that $\sigma$ is a CondCE.
\end{proof}

In addition, our definition makes a range of simplifying assumptions for mathematical simplicity.
Relaxing these assumptions points to natural extensions of the definition, some of which we give below:
\begin{itemize}
\item Instead of only two levels of acceptability for strategies (acceptable and non-acceptable), there could be more levels (say, virtuous, merely acceptable, and non-acceptable). Players may be willing to restrict their strategies to a given level as long as sufficiently many peers act at that level or higher. Such a model could more closely capture the gradual increase in public-good contributions with the contribution levels of others reported by \citet{FGF01fixed}.
\item In our definition, whether a strategy is acceptable for a player can be decided in isolation. Generalized definitions could define strategies as acceptable for player $i$ given the strategies played by other players. For example, driving on the left side of the road might be acceptable if most players drive on the left side, driving on the right side acceptable if most players drive on the right side, but driving on the opposite side to that of the majority is not acceptable.
\item In branch (a) of the definition, the player compares the expected level of cooperation, according to their beliefs, with their cooperation threshold. In extensions of the definition, 
players may evaluate the level
of
cooperation differently, for example,
by putting more weight on cooperation by peers to whom they are
connected in a social network.
Note that it may well be the case that players do not know the level
of cooperation of all other  players in a group; they are much more
likely to know it for members of their social network.  A player can
give weight 0 to players whose level of cooperation is not known, and
just give positive weight to players whose level of cooperation is known.

\item Our definition states that if the cooperation threshold of the first branch of the definition is met, cooperation can be sustained regardless of the potential gains in utility if the player were to best-respond. In a natural variant of our definition, the level of peer cooperation would determine a maximal amount of ``temptation'' of non-acceptable actions the player may resist.
\end{itemize}

\section{Preference-Based Interpretation}
\label{app:psychologicalproof}
\proppsychological*
\begin{proof}
\noindent\textbf{``$\Rightarrow$'':} Let $\sigma$ be a CondCE of the augmented game $G^+$.
For each player $i$, branch (a) or branch (b) (or both) of the definition of CondCE must apply.
If branch (a) applies, set $\theta_i \coloneqq \mathsf{principled}$ and otherwise set $\theta_i \coloneqq \mathsf{selfish}$.

We will show that $\sigma$ is an equilibrium of $G^\theta$.
First, for each player $i$ with selfish type, we know from branch (b) of CondCE that $\sigma_i$ is entirely supported on pure strategies that are best responses to $\sigma_{-i}$ in the underlying game.
Since $i$'s type is selfish, they never incur the penalty and $u_i^\theta(s; \sigma_{-i}) = u_i(s)$ for them.
Hence, we know that all selfish-type players are best-responding in $\sigma$ according to $G^\theta$.

Second, for each player $i$ with principled type, we know from branch (a) of CondCE that $\sum_{j \neq i} \sigma_j(A_j) \geq \alpha_i \, (n-1)$.
This means that, holding the mixed strategies $\sigma_{-i}$ fixed, player $i$'s payoff when they play a pure strategy $s_i$ simplifies to
\[ u_i(s_i,\sigma_{-i}) - c \cdot \bone\{s_i \notin A_i\}. \]
By the assumption of branch (a), any $s_i$ in the support of $\sigma_i$ is in
\[ \argmax_{s_i' \in A_i} u_i(s_i', \sigma_{-i}) = \argmax_{s_i' \in A_i} u_i^\theta(s_i', \sigma_{-i}).\]
Since, for any unacceptable $s_i' \notin A_i$, 
\[ u_i^\theta(s_i',\sigma_{-i}) = u_i(s_i', \sigma_{-i}) -c < u_i(s_i', \sigma_{-i}) - (\max_{s'' \in S} u_i(s'') - \min_{s'' \in S} u_i(s'')) \leq \min_{s'' \in S} u_i(s'') \leq u_i(s_i, \sigma_{-i}), \]
$s_i$ is a best response for $i$ in $G^\theta$ among all strategies. This shows that all principled-type players also satisfy the equilibrium condition; so $\sigma$ is an equilibrium in the psychological game. \medskip

\noindent\textbf{``$\Leftarrow$'':}
Let $\sigma$ be an equilibrium of $G^\theta$ for some given $\theta$.
We have to show that $\sigma$ is also a CondCE.
Indeed, fix any player $i$. If $\theta_i = \mathsf{selfish}$ or if it both holds that $\theta_i = \mathsf{principled}$ and that $\sum_{j \neq i} \sigma_j(A_j) < \alpha_i \, (n-1)$, they do not incur the cost $c$ no matter what strategy they deviate to. Hence, their utilities in the psychological game are just as in the normal-form game, so they must be best-responding there and satisfy branch (b).
Else, it must hold that $\theta_i = \mathsf{principled}$ and that $\sum_{j \neq i} \sigma_j(A_j) \geq \alpha_i \, (n-1)$.
This means that the player incurs the penalty $c$ iff they play an unacceptable strategy; since $c$ is so large, this means that any acceptable strategy is a better response than any unacceptable strategy, and hence that player $i$ must be randomizing over only acceptable strategies in the given equilibrium $\sigma$.
Since $i$'s payoff in $G^\theta$ is just as in the underlying game for any acceptable strategy they might consider, they are best responding among acceptable strategies.
This establishes CondCE through branch (a) and concludes the proof.
\end{proof}

\section{Deterrence}
\label{app:deterrenceproofs}
\subsection{Simple Centralized Punishment}
\label{app:centralizedalphaoneproof}

\begin{theorem}
\label{lem:ccealphaonechar}
Let $G^+$ be an augmented game based on the game $G$ such that $\alpha_i = 1$ for all $i \in N$. Then the mixed strategy profile $\sigma$ is a CondCE iff it is either a Nash equilibrium in $G$ or a Nash equilibrium in $G|_A$.
\end{theorem}
\begin{proof}
If $\sigma$ is a Nash equilibrium of $G$, it clearly satisfies the conditions for CondCE, always through branch (b).
Else, suppose that $\sigma$ is a Nash equilibrium of $G|_A$. Because all players always play acceptably in $\sigma$, the condition $\sum_{j \neq i} \sigma_j(A_j) \geq n-1$ is satisfied for all players, and all players are by definition best-responding in $A_i$, so $\sigma$ is a CondCE by using branch (a) for each player.

It remains to show that each CondCE $\sigma$ must also be a Nash equilibrium in one of the two games.
If any player $i$ plays a non-acceptable strategy with positive probability, note that the condition $\sum_{j \neq i'} \sigma_j(A_j) \geq n-1$ is violated for all $i' \neq i$, so they must be covered by the second branch of the definition of CondCE; and $i$ themselves must also be covered by this second branch because they play a non-acceptable strategy. Hence, all players are best-responding among the full strategy set, so $\sigma$ is a Nash equilibrium in $G$.
Otherwise, all players use acceptable strategies, and either branch implies that their strategies are best responses within $A_i$; hence $\sigma$ is a Nash equilibrium of $G|_A$.
\end{proof}

\thmdeterrencecentralizedalphaone*
\begin{proof}
The equivalence between the first and last statement is exactly \cref{lem:ccealphaonechar}.

It remains to prove the equivalence between the second and last statement.
If $(\sigma, \sigma_0)$ is a Nash equilibrium of the deterrence game $G'$, condition on whether $\sigma_0$ plays punishment ($\punish$) with positive probability.
If player 0 punishes with positive probability, note that they would obtain zero utility by deviating to not punishing, and that this is the highest possible payoff in the game for player 0.
Since they do not deviate, the equilibrium condition implies that player 0 also obtains payoff 0 in $\sigma$, i.e., that, whenever they punish, the number of unacceptable strategies being played is zero (so that the institution does not incur a cost because $f(0)=0$).
Because player $0$'s realized strategy is independent of the realizations of the other players' mixed strategies, this implies that no original player plays an unacceptable strategy with positive probability.
The payoff for any original player $i$ for any acceptable strategy is the same in the deterrence game as in the underlying game, so they must be best responding among acceptable strategies. This implies that $\sigma$ is a Nash equilibrium of $G|_A$.

Finally, suppose that player 0 punishes with zero probability.
Then, all original players' payoffs are exactly as in the underlying game, so they must be best-responding.
This implies that $\sigma$ is a Nash equilibrium of $G$. \medskip

For the converse direction, first suppose that $\sigma$ is a Nash equilibrium of $G$.
Then, $(\sigma, \nopunish)$ is a Nash equilibrium of $G'$: the institution gets its maximal possible payoff of zero, and all players' payoffs in the absence of punishment are as in the underlying game.
Else, suppose that $\sigma$ is a Nash equilibrium of $G|_A$.
Then, $(\sigma, \punish)$ is a Nash equilibrium of $G'$.
Player 0 still obtains zero payoff, since everybody only plays acceptable strategies and punishment is never carried out.
The players cannot improve their payoff by switching to an acceptable strategy (which would contradict the equilibrium assumption in $G|_A$), and they cannot improve their payoff by switching to an unacceptable strategy $\sigma_i'$, because that would incur the penalty $c$ and
\[ u_i'(\sigma_{-i}, \sigma_i', \punish) = u_i(\sigma_{-i}, \sigma_i') - c < u_i(\sigma_{-i}, \sigma_i') - (\max_{s \in S} u_i(s) - \min_{s \in A} u_i(s)) \leq \min_{s \in A} u_i(s) \leq u_i(\sigma) = u_i'(\sigma, \punish). \qedhere \]
\end{proof}

\subsection{Decentralized Punishment}
\label{app:decentralizedpunishment}
We start by giving the formal definition.
We denote the \emph{decentralized deterrence game} based on $G$ and a set of acceptable strategy profiles $A = A_1 \times \cdots \times A_n \subseteq S$ by $G'' = (N,X,u'',A)$.
The decentralized deterrence game is another normal-form game with the same players as in $G$.
Let $R \coloneqq \{\punish, \nopunish\}$ denote the possible punishment decisions.
Each player $i$'s pure strategies $X_i \coloneqq S_i \times R$ consist of pairs comprising a pure strategy in $G$ and a punishment decision.
If $\mu_i \in \Delta(X_i)$ is a mixed strategy, we write
$\sigma_i(s_i) \coloneqq \sum_{r_i \in R} \mu_i(s_i, r_i)$ for each $s_i \in S_i$ and 
$\rho_i(r_i) \coloneqq \sum_{s_i \in S_i} \mu_i(s_i, r_i)$ for each $r_i \in R$.
That is, $\sigma_i$ and $\rho_i$ denote the projections of $\mu_i$ on the first and second components of the strategies, respectively.

For a pure strategy profile $x \in X$, where player $i$'s pure strategy can be decomposed as $x_i = (s_i, r_i)$, player $i$'s payoff is
determined as follows.
\begin{itemize}
\item If $s \in A$, then $u_i''(x) = u_i(s)$, 
independent of players' decisions about punishment.
Intuitively, the punishment is not carried out in this case.
\item If $s \notin A$, then
$i$'s payoff depends on whether $i$ cooperates and on how many players
  play ``punish''.  Let $g: \IN \rightarrow \IR^+$ and $h: \IN
  \rightarrow \IR^+$ be functions where,
  intuitively, $g(k)$ represents the cost of punishing if $k$ other players also punish
and $h(k)$ represents the cost of being punished if $k$ players punish.
We assume $g$ to be strictly positive, that is, that punishment is costly
when carried out. 
We furthermore assume $h$ to be
nondecreasing (punishment hurts more the more players participate in it) and that $h(0)=0$ (punishment by no players has no effect).
We also assume that $h(k) > \max_{s \in S}
u_i(s) - \min_{s \in A} u_i(s)$, for all $k \geq 1$ and
each player $i$. That is, the punishment is sufficiently large to deter deviation from
any acceptable strategy; it
is larger than the most that can be gained by deviating from
an  acceptable strategy. Suppose that, among the players $j \neq i$, $k$ many play $\punish$. Then,
\[ 
u_i''(x) \coloneqq 
      \begin{cases} 
        u_i(s) & \text{if } s_i \in A_i \text{ and } r_i = \nopunish, \\
        u_i(s) - g(k) & \text{if } s_i \in A_i \text{ and } r_i = \punish, \\
        u_i(s) - h(k) & \text{if } s_i \notin A_i \text{ and } r_i = \nopunish, \\
        u_i(s) - g(k) - h(k+1) & \text{if } s_i \notin A_i \text{ and } r_i = \punish.
      \end{cases}
\]
        \end{itemize}

\noindent For brevity, we can define the payoffs as follows, where $\bone$ denotes the 0--1 indicator of a predicate:
\begin{align*}
u_i''(x) = u_i(s) - \bone\{s_i \notin A_i\} \cdot h(\#\text{punishers}) - \bone\{r_i=\punish \land s \notin A\} \cdot g(\#\text{other punishers}).
\end{align*}

The following result characterizes Nash equilibria in decentralized deterrence games.
\begin{proposition}
\label{prop:decentralizedtonash}
Let $G''$ be a decentralized deterrence game based on $G$, and let
$\mu$ be a mixed Nash equilibrium of $G''$ with projections $\sigma$ and $\rho$.
\begin{enumerate}
  \item[(i)] If no player punishes with positive probability (i.e., $\rho_i = \nopunish$ for all $i \in N$), then $\sigma$ is a Nash equilibrium of $G$.
  \item[(ii)] If at least two players punish with positive probability, or if one player punishes with positive probability and their strategy independently mixes over the in-game strategy and punishment decision ($\mu_i = \sigma_i \otimes \rho_i$), then $\sigma$ is a Nash equilibrium of $G|_A$.
\end{enumerate}
  \end{proposition}
\begin{proof}
We begin by establishing part (i).
If no players punish with positive probability, note that the payoffs in the decentralized deterrence game $u_i''(\sigma \otimes \nopunish)$ coincide with the payoffs $u_i(\sigma)$ in the underlying game for all $\sigma$, since neither costs for punishing nor being punished are ever realized (since $h(0)=0$, by assumption).
Now, suppose that $\mu$ has this shape $\sigma \otimes \nopunish$.
If $\sigma$ were not a Nash equilibrium of $G$, that is, if some player $i$ could benefit by deviating to a strategy $\sigma_i'$, then player $i$ could benefit by deviating to $\sigma_i' \otimes \nopunish$ in $G''$, contradicting the assumption that $\mu$ is a Nash equilibrium.

For part (ii), let us first establish that no players play unacceptably with positive probability.
To show this, suppose first that two distinct players $i_1, i_2$ punish with positive probability.
If any player $j$ (which may be $i_1$ or $i_2$) were playing an unacceptable strategy with positive probability, then there is a player $i' \in \{i_1, i_2\} \setminus \{j\}$ who incurs the penalty $g(k) > 0$ with positive probability.\footnote{Usually, $i_1$ and $i_2$ will incur this penalty. The exception is if $j$ is one of these two players, in which case $j$ themselves might avoid the penalty by only punishing when they play acceptably.}
Then, $i'$ could benefit by deviating from $\mu_{i'}$ to $\sigma_{i'} \otimes \nopunish$, contradicting the equilibrium assumption.
Now, suppose instead that there is only one player $i$ punishing with positive probability, but that player does not correlate $\sigma_i$ and $\rho_i$.
Then, any player $j$ playing an unacceptable strategy with positive probability will make non-punishment a profitable deviation for player $i$, again contradicting the equilibrium assumption.\footnote{The independence assumption means that, if $j$ and $i$ coincide, there is positive probability that $i$ simultaneously punishes and plays unacceptably.}

Hence, the support of $\sigma$ must be in $A$.
Note that, for any $\mu'$ whose corresponding $\sigma'$ is supported on $A$, the payoffs in the decentralized deterrence game coincide with those of the underlying game, because punishment is never necessary.
As a result, if some $\sigma_i$ were not a best response in $G|_A$, i.e., if $i$ could deviate to $\sigma_i' \in \Delta(A_i)$ for a better payoff, $i$ could increase their payoff by the same amount in $G''$ by deviating to, say, $\sigma_i' \otimes \nopunish$, which would contradict the assumption that $\mu$ is an equilibrium of $G''$.
This establishes part (ii).
\end{proof}
  
\begin{proposition}
\label{prop:pairnashwithpunishment}
If $G''$ is a decentralized deterrence game based on $G$ and the mixed strategy profile $\mu$ satisfies one of the following two conditions, it is a Nash equilibrium in $G''$:
\begin{enumerate}
\item[(i)] $\rho_i = \nopunish$ for all players $i$ and $\sigma$ is a Nash equilibrium of $G$.
\item[(ii$'$)] $\rho_j = \punish$ for at least two players $j$ and $\sigma$ is a Nash equilibrium of $G|_A$.
\end{enumerate}
\end{proposition}
\begin{proof}
Assume that condition (i) applies, and suppose that there were a profitable deviation $\mu_i'$.
Since not punishing weakly dominates punishing, we may assume without loss of generality that $\rho_i' = \nopunish$.
Since nobody punishes with positive probability, the utilities of the deterrence game continue to coincide with the utilities of the underlying game, in which no deviation is possible by the assumption that $\sigma$ is a Nash equilibrium of $G$.

Now, suppose instead that condition (ii$'$) applies, and assume, for contradiction, that player $i$ has a beneficial deviation $\mu_i'$.
Again, we may assume that $\rho_i' = \nopunish$ without loss of generality.
Decompose $\sigma_i'$ as a convex combination $\beta \cdot \sigma_A' + (1-\beta) \cdot \sigma_{\bar{A}}'$ (for some $0 \leq \beta \leq 1$) of an acceptable mixed strategy $\sigma_A'$ and a mixed strategy $\sigma_{\bar{A}}'$ supported on non-acceptable strategies.

If the support of $\sigma_i'$ were entirely acceptable (i.e., $\beta = 1$), then even after the deviation only acceptable strategies are played, so the payoffs are as in the underlying game, and the player cannot profit from the deviation since, by assumption, $\sigma_i$ is a best response among acceptable strategies.

It follows that $\beta < 1$.
But observe that
   \begin{align*}
u_i''\big(\mu_{-i}, (\sigma_{\bar{A}}' \otimes \nopunish)\big)
\leq{} &u_i(\sigma_{-i},\sigma_{\bar{A}}') - h(1) \\
<{} &u_i(\sigma_{-i},\sigma_{\bar{A}}') - \max_{s \in S} u_i(s) + \min_{s \in A} u_i(s) \\
\leq{} &\min_{s \in A} u_i(s) \\
\leq{} &u_i(\sigma) = u_i''\big(\mu_{-i}, (\sigma_i \otimes \nopunish)\big),
\end{align*}
where the $h(1)$ term comes from the fact that at least one player other than $i$ deterministically punishes.
This inequality shows that the deviation $(\beta \cdot \sigma_A' + (1-\beta) \cdot \sigma_i) \otimes \nopunish$ leads to higher payoff than the original deviation $\sigma_i' \otimes \nopunish$.
But this is a deviation with only acceptable strategies, which we already have shown above not to be profitable.
This shows that condition (ii$'$) indeed implies a Nash equilibrium in $G''$.
\end{proof}

Putting these elements together proves the main theorem of this section:
\thmdecentralizeddeterrence*
\begin{proof}
For the first bullet point, if $\sigma$ is a CondCE for $G^+$, since all thresholds $\alpha_i$ are 1 by assumption and by \cref{lem:ccealphaonechar}, $\sigma$ is either a Nash equilibrium of $G$ or of $G|_A$.
Then, \cref{prop:pairnashwithpunishment} shows how to pair $\sigma$ with punishment choices to yield a Nash equilibrium of $G''$.

For the remaining bullet points, let $\mu$ be a Nash equilibrium of $G''$ satisfying either precondition.
By \cref{prop:decentralizedtonash}, we obtain that $\sigma$ is either a Nash equilibrium of $G$ or $G|_A$.
Using \cref{lem:ccealphaonechar} again, we conclude that $\sigma$ is a CondCE of $G^+$, as claimed.
\end{proof}

\subsection{Complex Centralized Punishment}
\label{app:complexcentralizedpunishment}

Given an arbitrary augmented game $G^+=(N,S,u,A,\alpha)$, we define the complex deterrence game $G'''$ as a normal-form game.
Its set of players $N \dotcup \{0\}$ contains one additional player, representing the institution.
The institution's pure strategies are
\[ \left\{ (\lambda, \rho) \in [0,n] \times R^n \, \middle|\, \lambda < \alpha_i (n-1) + 1 \Rightarrow \rho_i = \nopunish \text{ for all } i \in N \right\}. \]
The institution's payoffs are
\[ u_0'''((\lambda, \rho), s_{-0}) \coloneqq - \gamma \cdot \left(\lambda - \sum_{i \in N} \bone\{s_i \in A_i\}\right)^2 - f\left(\sum_{i \in N} \bone\{s_i \notin A_i \land \rho_i = \punish\}\right), \]
for some arbitrary parameter $\gamma > 0$ and a function $f : \mathbb{N} \to \mathbb{R}^+$ such that $f(0) = 0$ and $f(k) > 0$ for all $k \geq 1$.
All original players $i \in N$ have pure strategies $S_i$ as in the underlying game, and payoffs
\[ u_i'''((\lambda, \rho), s_{-0}) \coloneqq u_i(s_{-0}) - c \cdot \bone\{\rho_i = \punish \land s_i \notin A_i\}, \]
for some $c$ such that $c > \max_{s \in S} u_i(s) - \min_{s \in S} u_i(s)$ for all $i \in N$.

\thmcomplexdeterrence*
\begin{proof}
First, let $\sigma$ be a CondCE for $G^+$.
Let player 0 play a pure strategy $(\lambda, \rho)$ such that $\lambda = \sum_{i \in N} \sigma_i(A_i)$ and such that $\rho_i = \punish$ for all players $i$ for whom branch (a) of the definition of CondCE applies, and $\rho_i = \nopunish$ for all other $i$.
Note that this satisfies the restriction on player $0$'s pure strategies, since, for any player $i$ for whom punishment is activated, it holds by branch (a) that $\sum_{j \neq i} \sigma_j(A_j) \geq \alpha_i \, (n-1)$ and that $\sigma_i(A_i) = 1$, so $\sum_{j \in N} \sigma_j(A_j) \geq \alpha_i \, (n-1) + 1$, as required.

Then, $(\sigma, (\lambda, \rho))$ is a Nash equilibrium in $G'''$.
Indeed, consider player 0 for now.
Because the squared error is a proper scoring rule, choosing $\lambda$ as the actual expected number of acceptable strategies maximizes the first summand in 0's utility; the second term has value 0 because all players $i$ for whom punishment is active ($\rho_i = \punish$) do not play an unacceptable strategy with positive probability by branch (a).
This means that player 0 is independently maximizing both summands of their payoff, i.e., is best responding.
Now, consider any original player $i \in N$.
If branch (a) of the definition of CondCE applies to them, they best respond among acceptable strategies.
Since $\rho_i = \punish$, any non-acceptable strategy would incur the large penalty, and hence be a worse response.
This shows that players $i$ for whom branch (a) holds are best responding.
If only branch (b) of the definition holds, they are already best responding in terms of the underlying game. Simultaneously, punishment is not active ($\rho_i = \nopunish$), so their payoffs in the complex deterrence game are the same, so they are also best responding there.

For the converse direction, let $(\sigma, \sigma_0)$ be a Nash equilibrium of the complex deterrence game.
Start again with player 0.
By our observations above, the first summand of their payoff is uniquely maximized by estimating the expected level of acceptable strategies, and the second summand can always be made zero by not activating any punishment.
For this not to be a better response, it follows that the first component of player 0's strategy is deterministically estimating the correct $\lambda = \sum_{i \in N} \sigma_i(A_i)$ and that all players $i$ who are punished with positive probability are always playing acceptable strategies.
For any player $i \in N$ who is punished with zero probability, the payoffs are as in the underlying game.
So they must be best responding according to the underlying game, and branch (b) must apply to them.
For any player $i \in N$ who is punished with positive probability, we know by the above that $i$ only plays acceptable strategies, and that $\sum_{j} \sigma_j(A_j) \geq \alpha_i \, (n-1) +1$, hence that $\sum_{j \neq i} \sigma_j(A_j) \geq \alpha_i \, (n-1)$.
Since none of the acceptable strategies incur the punishment, the equilibrium condition means that the pure strategies in the support of $\sigma_i$ are best responses among $A_i$, so $i$ satisfies the conditions of branch (a) of CondCE.
This establishes that $\sigma$ is a CondCE.
\end{proof}

\section{Equilibria of Cooperation Dynamics}
\label{app:dynamicproofs}
\label{app:granovetterproof}
\granovetterprop*{}
\begin{proof}
We first show that cooperators in an equilibrium must be a prefix of players.
Suppose that not, and that player $i$ does not cooperate but player $j > i$ does.
From the perspective of player $i$, one more of their peers (namely, $j$) cooperates than from the perspective of player $j$; simultaneously, $i$'s cooperation threshold is no higher by sortedness. If $j$ cooperates, then $i$'s cooperation condition is also met, which contradicts the assumption of equilibrium.

It follows that the prefix $1, \dots, t$ is a stable set of cooperators iff player $t$ cooperates in this situation (if $t=0$, this requirement is vacuous) and player $t+1$ defects (if $t=n$, this requirement is vacuous).
Player $t$ cooperates in this situation, in which $t-1$ of their $n-1$
peers cooperate, iff $\alpha_t \leq \frac{t-1}{n-1}$. 
Similarly, player $t+1$ defects in this situation iff $\alpha_{t+1} > \frac{t}{n-1}$.
The three-point characterization follows by case distinction on $t$.

To see that an equilibrium always exists, consider the function
\begin{equation*}
H : \{1, \dots, n\} \to \mathbb{R} \cup \{\infty\}, \quad i \mapsto \alpha_i - \frac{i-1}{n-1}.
 \end{equation*}
($H$ is the difference of the two curves in \cref{fig:alpha}.)

Rephrased in terms of this function, cooperation by a prefix of length $t$ is an equilibrium iff
\begin{enumerate}
\item[(i)] $t=0$ and $H(1) > 0$;
\item[(ii)] $t=n$ and $H(n) \leq 0$; or
\item[(iii)] $1 \leq t \leq n-1$, $H(t) \leq 0$, and $H(t+1) > 0$.
\end{enumerate}
If $H(1) \leq 0$ and $H(n) > 0$ (i.e., the first two cases do not apply), there must exist some $t$ such that $H(t) \leq 0$ and $H(t+1) > 0$, so the third case must apply to some $t$.
\end{proof}

\thmrandomlimit*
\begin{proof}
Suppose, first, that the set of cooperators is a subset of $[t] = \{1, \dots, t\}$ at some point, and that player $i \notin [t]$ is selected.\footnote{If $t=n$, no such $i$ exists, so the claims of this paragraph are vacuously true.}
Player $i$ will keep defecting because $\alpha_i \geq \alpha_{t+1} > t/(n-1)$, which is an upper bound on the number of cooperators divided by $n-1$.
Because no player $i \notin [t]$ can be the first one to switch back to cooperation, no player $i \notin [t]$ will ever cooperate again if, at some point in time, the set of cooperators is contained in $[t]$.

Next, observe that, from any state of the Markov chain, there is a positive probability of moving to the empty cooperator set in $n$ steps: these $n$ steps can choose each player in turn and the $\epsilon$-probability event can lead them to defect no matter what the level of peer cooperation.
This implies that the Markov chain has a single closed communicating class, namely the set $C$ of all states reachable from the no-cooperation state.
Indeed, any closed class must contain the no-cooperation state by the above and every state reachable from it, and a state not reachable from no-cooperation can by definition not be in the same communicating class as no-cooperation.
This means that the Markov chain will eventually get absorbed into $C$.
Since $C$ is finite and irreducible, it has a unique stationary distribution, supported exactly on $C$.

Since the no-cooperation state has a positive-probability self-loop (say, by selecting an arbitrary player and hitting the $\epsilon$-probability event), the class $C$ containing it is aperiodic, the limiting distribution exists, and must coincide with the stationary distribution above.
The beginning of this proof shows that any state with cooperation outside of $[t]$ is not part of $C$, so cooperation is never higher than $t$ in the support of the stationary distribution.

To show that any number of cooperators between $0$ and $t$ occurs with positive probability in the stationary distribution, observe that any such level $t'$ can be reached from no-cooperation: select players $i=1, \dots, t'$ in order, always determining the principled type with the $(1-\epsilon)$-probability event. Because, when player $i$ is considered, currently $i-1$ of their peers are cooperating, but $\alpha_i \leq (i-1)/(n-1)$ by the minimality of $t$, player $i$ will start cooperating.
After these steps, the cooperation level is exactly $t'$.
Since this state is part of $C$, it is in the support of the limiting distribution.
\end{proof}

\section{Experimental Details}
The experiment for \cref{fig:randomdynamic} was run on a 2023 MacBook Pro, 14-inch with an Apple M3 chip and 16 GB of RAM.
The operating system was Tahoe 26.5.2, and the experiments ran using Python 3.12.5 and NumPy 2.0.1.
The experiment for the figure ran in about 6 minutes.
\fi

\end{document}